# Curriculum-Aligned Formal Program Specification Using a Locally Fine-Tuned Small Language Model: Benchmark Evaluation and Student Perceptions

**Kovan Mzwri, Márta Turcsányi-Szabo, Zsuzsa Pluhár**

Department of Media & Educational Technology, Faculty of Informatics, Eötvös Loránd University, Pázmány Péter sétány 1/C, 1117 Budapest, Hungary

**Email:** kovan@inf.elte.hu | tszmarta@inf.elte.hu | pluharzs@inf.elte.hu

**Corresponding author:** Kovan Mzwri (kovan@inf.elte.hu; Tel.: +36 70 743 8561)

**ORCID IDs:** Kovan Mzwri: 0000-0001-6880-2796; Márta Turcsányi-Szabo: 0000-0002-8962-1959; Zsuzsa Pluhár: 0000-0003-2688-4652

## Abstract

As generative AI increasingly supports code generation, problem formulation and formal specification remain essential skills in programming education, yet general-purpose model responses may bypass these foundational stages of problem solving. This study evaluated whether local, parameter-efficient fine-tuning improves alignment with course-defined Input, Output, Preconditions, and Postconditions and examined student perceptions of the resulting learning support. An instruction-tuned Gemma 2 2B model was adapted using Low-Rank Adaptation (LoRA) and a dataset of 3,000 instruction–response instances covering summation and counting patterns (2,700 training; 300 validation). Fine-tuning was conducted on an Apple M1 Pro computer with 16 GB of unified memory, and the adapted model was deployed as a Program Specification Knowledge Base within the Canvas-integrated Ask ME assistant. For technical evaluation, the base and fine-tuned models each generated responses to the same 200 held-out tasks; expert rubric scoring distinguished semantic correctness from formal representation. Student perceptions were examined through specification-specific items selected from the original post-course survey (101 respondents), supplemented by optional satisfaction ratings for in-scope interactions. The fine-tuned model achieved 83.4% of the maximum rubric score, compared with 43.8% for the base model; formal-representation scores were 84.9% and 17.3%, respectively. Agreement across the four survey dimensions ranged from 81.2% to 92.1%, and 93.4% of submitted ratings for in-scope interactions were four or five stars. The findings indicate that a locally adapted small language model can generate more course-aligned formal specifications within a bounded task domain, alongside positive student perceptions. Whether this support improves independent learning outcomes or generalizes beyond summation and counting remains untested.

**Keywords:** Programming education; Large language models; Parameter-efficient fine-tuning; Formal program specifications; Smart learning environments; Learning management systems; Student perceptions; Artificial intelligence in education

# 1 Introduction

Programming education requires students to do more than produce executable code. They must analyse a problem, identify its relevant information, state the conditions under which a solution is valid, and express the intended result before implementation. In the present course, this work is represented through four components: Input, Output, Preconditions, and Postconditions. Students must therefore translate a natural-language problem into a structured specification that identifies variables and domains, constrains admissible inputs, and defines the intended input-output relationship. This is a demanding task because it requires students to coordinate problem interpretation, logical constraints, and formal notation. Contract construction can be integrated into programming education to connect formal specifications with implementation and reasoning about program correctness (Gegg-Harrison, 2005).

Large language models (LLMs) offer a potential source of on-demand support for this task because they can interpret natural-language prompts and generate programming-related responses. Their capability, however, does not automatically make their responses instructionally appropriate. Code-capable models can solve introductory programming tasks (Finnie-Ansley et al., 2022), but a response that supplies an algorithm or source code may be misaligned with an exercise whose objective is a formal program specification, potentially bypassing critical problem-formulation stages for novice learners (Prather et al., 2023). Related research on generating formal specifications from program code also reports challenges in producing specifications that pass formal verification (Ma et al., 2025). Additionally, reliance on cloud-based proprietary models introduces challenges for course continuity, as their behavior can change between service versions (Chen et al., 2024), undermining the consistency required for a stable semester-long curriculum; a locally hosted, fixed-weight model mitigates this risk.

As generative AI systems become increasingly capable of producing executable code from natural-language descriptions, programming education must continue to emphasize fundamental problem-solving and algorithmic-thinking skills (Denny et al., 2024; Dickey et al., 2024). These competencies extend beyond syntactic code production to include problem formulation, decomposition, abstraction, algorithm design, and the critical evaluation of proposed solutions, reflecting the broader principles of computational thinking (Wing, 2006). In AI-assisted programming contexts, these skills remain essential for accurately communicating requirements, evaluating generated solutions, and identifying potential errors. Accordingly, the ability to translate natural-language programming tasks into precise, unambiguous formal specifications represents an important educational objective, reinforcing students' capacity to reason about program behaviour and intended outcomes before implementation.

This study builds on Ask ME, an LMS-integrated educational assistant previously introduced through Dynamic Course Content Integration (DCCI). The earlier study demonstrated how structured course content retrieved from the learning management system could be incorporated into LLM interactions and reported positive student perceptions of LMS integration, alongside concerns about over-reliance on AI tools (Mzwri & Turcsányi-Szabo, 2026). Although the fine-tuned Program Specification Knowledge Base was available as part of the original Ask ME deployment, the previous study did not specifically evaluate its effectiveness in generating formal program specifications or compare its performance with that of the base model. The present study addresses this gap by systematically evaluating a domain-specific fine-tuned model designed to generate formal program specifications for the summation and counting patterns taught in the course. Fine-tuning is particularly relevant in this context because it enables adaptation to recurring task structures and course-specific specification notation, complementing the contextual support provided through LMS integration.

The study also examines whether this adaptation can be developed with locally available resources. Low-Rank Adaptation (LoRA) makes such work feasible by learning low-rank updates while keeping pretrained weights fixed (Hu et al., 2022). Local deployment can increase institutional control over data handling and reduce reliance on external model services, addressing privacy and security concerns relevant to educational AI (Kasneci et al., 2023; Li et al., 2025). Local feasibility alone, however, does not establish educational value. The fine-tuned model must generate specifications that are both semantically correct and expressed in the formal notation required by the course, while the student-facing tool must be evaluated separately for how learners experience its support.

Accordingly, the study asks two questions: RQ1 asks how effectively a fine-tuned small-scale LLM, developed using locally available computational resources, generates accurate program specifications from natural-language programming tasks compared with the base model. RQ2 asks how students perceive the effectiveness of the fine-tuned knowledge base in supporting their understanding of program specification tasks, specifically across four facets: task completion, conceptual understanding, notational conformity, and ease of access. The study answers these questions through a 200-task expert-curated benchmark, where generated specifications are evaluated against ground-truth solutions using an analytic rubric that separates semantic correctness (whether the model understood the task) from formal representation (whether the output conformed to the course-defined notation and structural template). These technical results are then linked to student perceptions, measured through specification-specific survey items ($n = 101$) and optional turn-level ratings for summation and counting interactions.

The study makes three contributions. First, it demonstrates that a small, locally hosted language model can be fine-tuned to generate course-conformant formal specifications, achieving 83.4% of the maximum rubric score on a 200-task benchmark. Second, it shows that LoRA-based adaptation can improve course-specific representational conformity without full-parameter retraining, consistent with prior research on parameter-efficient language-model adaptation. Third, it proposes "scope contamination" as a plausible explanation for why student perceptions of a specialized AI tool may be disproportionately affected by its failures on out-of-scope queries, offering practical guidance for the design and deployment of educational AI systems.

# 2 Literature Review

Formal program specification provides a language for stating what a program must accomplish independently of how it is implemented. Hoare’s (1969) axiomatic account of program correctness links an initial condition, a command, and a resulting condition. This relationship is commonly represented as a Hoare triple, $\{P\}\,C\,\{Q\}$, in which $P$ is a precondition and $Q$ is a postcondition. Although the present course uses a novice-oriented Input–Output–Precondition–Postcondition format rather than a full verification calculus, the structure retains the central distinction between assumptions about the program state and the properties that should hold after execution. Meyer’s (1992) account of design by contract similarly frames preconditions and postconditions as explicit agreements about software behaviour. The practical implication for introductory programming is important: a specification is not a prose preface to code. It identifies the relevant variables and domains, constrains admissible inputs, and states the intended input–output relationship. Gegg-Harrison (2005) described an approach in which students specify a postcondition, implement the program, and then derive its precondition through reasoning about correctness, integrating contract construction with program development. These foundations justify evaluating both semantic correctness and formal representation. A response may identify the correct computation yet remain incomplete if it omits domains, bounds, or a formal postcondition.

Code-capable LLMs make this distinction more urgent. Finnie-Ansley et al. (2022) showed that Codex could solve introductory-programming problems, challenging assumptions about what conventional assessments demonstrate. In contrast, Liffiton et al. (2023) designed CodeHelp with guardrails to provide assistance without directly disclosing solutions. Kazemitabaar et al. (2023) found improved code-authoring performance without reduced manual code-modification performance, while Prather et al. (2023) discuss risks of over-reliance and bypassing learning processes. Nathaniel et al.’s (2025) review further identifies over-reliance, pedagogical alignment, and preservation of higher-order reasoning as recurring concerns; however, the literature largely concerns code, debugging, and explanations rather than course-defined formal specifications. This aligns with Zawacki-Richter et al.’s (2019) broader observation that AI-in-higher-education research often has a limited connection to educational theory. A response that supplies code while omitting a postcondition may be useful in a general programming context but misaligned with a specification-learning objective, a concern related to the challenges of generating verifiable specifications from code studied by Ma et al. (2025). Moreover, relying on external proprietary APIs introduces challenges for semester-long course continuity because model behavior can change between service versions (Chen et al., 2024). Geirhos et al. (2020) describe shortcut learning as reliance on decision rules that work on standard benchmarks but fail in more challenging settings. Their analysis motivates testing performance against the specific instructional objective rather than assuming that success at code generation transfers to formal specification.

Course grounding and model adaptation address complementary design problems. Retrieval-augmented generation uses external information at inference time to combine parametric knowledge with non-parametric evidence; Lewis et al. (2020) showed its value for knowledge-intensive generation. Educational chatbots can support information provision, tutoring, and administrative functions, but this breadth makes task-specific evaluation necessary (Okonkwo & Ade-Ibijola, 2021). Previous studies demonstrated the use of APIs to connect educational chatbots with MOOC course content and external knowledge sources (Mzwri & Turcsányi-Szabo, 2023a), as well as search-engine-based retrieval mechanisms to support dynamic knowledge acquisition in educational question-answering systems (Mzwri & Turcsányi-Szabo, 2023b). In the subsequent Ask ME study, Mzwri and Turcsányi-Szabo (2026) introduced Dynamic Course Content Integration (DCCI), incorporating structured Canvas LMS content into LLM interactions through prompt engineering. The study reported positive student perceptions of course integration and content consistency, while identifying concerns about over-reliance on AI tools. Nevertheless, inference-time contextualization remains subject to context-window constraints and, when implemented using external cloud-based models, introduces data-governance considerations. Furthermore, providing relevant course content does not necessarily ensure that generated responses conform to specialized formal notation.

Whereas retrieval supplies current course information as non-parametric context (Lewis et al., 2020), parameter-efficient fine-tuning adapts selected model parameters to promote more consistent generation of recurring response structures and course-specific representational conventions.

Parameter-efficient adaptation makes comparison between base and fine-tuned models practicable in resource-constrained educational settings. Full fine-tuning of language models is often beyond the computational and financial capacity of an individual course team. Hu et al. (2022) proposed low-rank adaptation (LoRA), a parameter-efficient approach that freezes the pretrained weights and learns low-rank updates within selected layers. Across the language-model tasks studied by Hu et al., LoRA achieved competitive quality with substantially fewer trainable parameters and without additional inference latency relative to the approaches considered. Aghajanyan et al. (2021) found a low intrinsic dimensionality for language-model fine-tuning, providing related evidence that downstream adaptation can be parameter efficient. Recent work on memory-efficient fine-tuning has further lowered the hardware barrier (Dettmers et al., 2023). The technical contribution makes domain adaptation more feasible where hardware, time, or data-governance constraints limit full-model training.

Nevertheless, the LoRA literature does not by itself establish educational effectiveness. Performance on general language-model benchmarks does not show that a locally adapted model can generate a course-specific formal representation, nor does it show that students find the resulting support useful. The educational question is more specific: can a small model, adapted on examples of the course’s formal specification convention, produce outputs that are both semantically accurate and representationally aligned? This requires a benchmark built from the instructional target rather than a generic code-generation benchmark.

Educational evaluation should also distinguish outcomes that are often conflated. Technical quality concerns whether an output meets an external standard; turn-level satisfaction reflects a learner’s immediate response to it; broader perceptions concern usefulness and usability; and learning outcomes require evidence of change in knowledge or performance. The Technology Acceptance

Model (TAM) provides a basis for interpreting perceived usefulness and perceived ease of use (Davis, 1989). Self-determination theory (SDT) offers a complementary motivational lens, identifying autonomy and competence as psychological needs associated with self-motivation and well-being (Ryan & Deci, 2000). For an educational assistant, on-demand support may facilitate autonomous help seeking, while comprehensible and appropriately scoped explanations may support perceived competence. However, neither framework implies that using an AI assistant necessarily produces autonomous learning, enhanced competence, or actual learning gains—a distinction consistent with broader concerns about learning processes in AI-assisted computing education (Prather et al., 2023). In the present study, TAM- and SDT-informed survey items were administered at the overall Ask ME system level and are therefore considered contextual indicators of students’ perceptions of the broader learning environment rather than direct measures of the fine-tuned Program Specification Knowledge Base. The knowledge-base-specific perceptual evaluation focuses on four dimensions: perceived task completion, conceptual understanding, notational conformity, and ease of access. This distinction enables a more focused interpretation of students’ perceptions of the specialized tool while maintaining a connection to established educational and technology acceptance frameworks, addressing calls for stronger integration of AI research with educational theory (Zawacki-Richter et al., 2019).

Taken together, the literature leaves a specific gap: there is limited evidence on whether a small, locally adapted LLM can generate course-defined Input–Output–Precondition–Postcondition specifications that are both semantically accurate and formally aligned with the notation students are expected to learn. Recent work on LLM-based specification generation from program code has begun to address the technical difficulty of producing valid formal specifications (Ma et al., 2025), but has not examined whether a locally deployable small model can achieve course-specific representational alignment, nor how students perceive such a tool. The present study addresses this gap by comparing base and LoRA-adapted models on 200 expert-curated summation and counting tasks, using a rubric that separates semantic correctness from formal representation. It complements this technical comparison with four specification-specific survey items and optional turn-level ratings from interactions within the fine-tuning scope. This design does not claim learning gains; instead, it evaluates course-aligned output quality and student perceptions for a narrowly defined programming-design task.

# 3 System Development

To extend the capabilities of the Ask ME AI assistant, a domain-specific fine-tuning process was conducted for program specification tasks. The resulting fine-tuned model was deployed as the generative component of a specialised Ask ME module, termed the Program Specification Knowledge Base.

The knowledge base supports the generation of structured program specifications comprising Input, Output, Preconditions, and Postconditions. Students can submit natural-language descriptions of programming tasks, and the system generates corresponding specifications using the fine-tuned model. The model was trained to support summation and counting patterns. This functionality is intended to help students move from informal problem descriptions to course-defined formal program specifications expressed through the required mathematical notation, while reinforcing their understanding of programming patterns and specification principles.

Figure 1 illustrates the system architecture and the integration of the Program Specification Knowledge Base. Students interact with the Ask ME bot directly within the Canvas LMS. When a query is submitted, the Ask ME Hosting Server processes the request. General course queries and real-time context retrieval are routed to the Gemini 1.5 Flash model, whereas queries requiring program specifications are directed to the locally hosted, fine-tuned Gemma 2 2B model (highlighted in green).

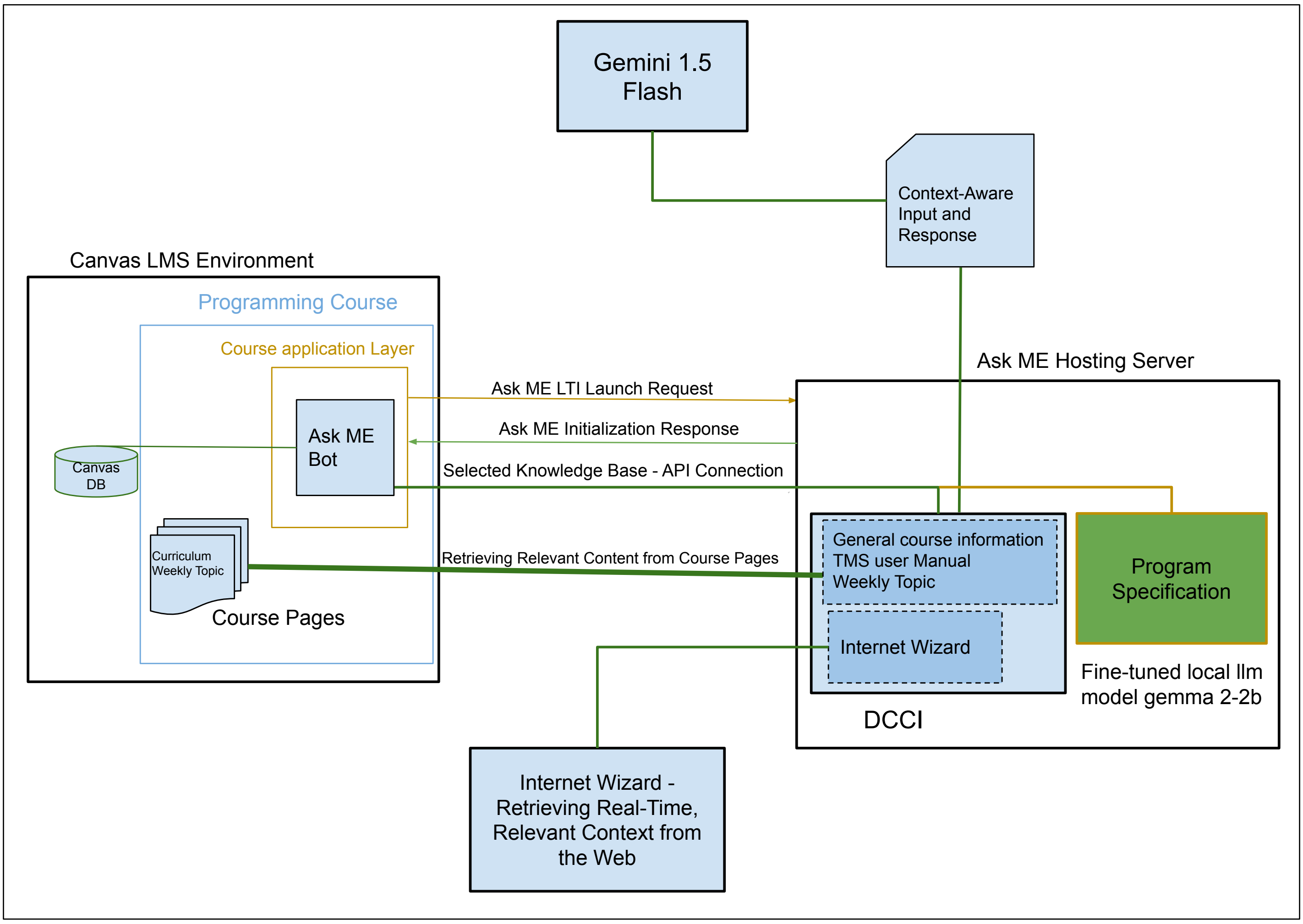

**Fig. 1** System architecture of Ask ME, highlighting the integration of the fine-tuned Program Specification Knowledge Base.

## 3.1 Fine-Tuning Procedure

The base model was the instruction-tuned Gemma 2 2B checkpoint (gemma-2-2b-it). It was selected because its relatively compact parameter scale enabled local adaptation within the available hardware constraints. Gemma 2 is an open-weight family of transformer-based language models available at multiple parameter scales, including 2B parameters trained on diverse textual, code, and mathematical data (Google, n.d.). Although the base model is capable of generating programming-related responses, it was not expected to consistently reproduce the course-specific structure and formal notation required for Input, Output, Preconditions, and Postconditions without domain adaptation.

A dataset of 3,000 JSON Lines (JSONL) training instances was prepared from course materials and formatted according to the input requirements of the selected model and fine-tuning framework. Each instance paired a natural-language programming task with a corresponding course-defined formal specification comprising Input, Output, Preconditions, and Postconditions. The dataset focused on summation and counting tasks and included variation in task wording, variable names, input constraints, and contextual scenarios. Of the 3,000 instances, 2,700 were used for training and 300 for validation. The validation data were used to monitor the fine-tuning process and support checkpoint selection, whereas a separate 200-task benchmark was reserved exclusively for the final comparison between the base and fine-tuned models. Table 1 presents a representative JSONL training instance and its corresponding mathematical representation, illustrating the instruction–response structure used for supervised fine-tuning and the course-defined Input, Output, Precondition, and Postcondition components.

To expand the training dataset, a human-reviewed, seed-example-guided LLM-based synthetic data generation strategy was employed. Existing programming tasks served as seed examples, providing the LLM with domain-specific references for generating additional tasks and variations of existing ones. The generation process combined the creation of new task instances with the reformulation and contextual modification of existing tasks, while maintaining their relevance to the targeted programming concepts, particularly summation and counting patterns.

**Table 1.** Representative JSONL[1] training instance for the counting programming pattern: (a) instruction–response representation used for supervised fine-tuning and (b) corresponding mathematical specification for counting months in which income exceeds expenses.

**a**

````
{"text": "<bos><start_of_turn>user\n
Write a program specification to count the number of months in which a person's
income exceeds their expenses. The monthly income and expenses are stored in two
arrays of N real numbers?\n
<end_of_turn>\n
<start_of_turn>model\n
 Below is the specification for this task:\n
```Specification \n
 **In:** n \u2208 N, income[1..n] \u2208 R, expenses[1..n] \u2208 R  // Here, n
is the count of months, while income and expenses are arrays that represent the
financial figures for each month.\n
\n
- **Out:** count \u2208 N₀  // The result will be a count of the months in which
person's income exceeds their expenses.\n
\n
- **Prec:** n > 0  // The number of months must be a positive integer.\n
\n
- **Postc:** count = SUM(i=1..n, 1, income[i] > expenses[i])  // The total count
reflects the number of months where income surpasses expenses.\n
```<end_of_turn><eos>"}
````

**b**

| | |
|---|---|
| **Input** | $n \in \mathbb{N}, \quad \text{income}[1..n] \in \mathbb{R}, \quad \text{expenses}[1..n] \in \mathbb{R}$ |
| **Output** | $count \in \mathbb{N}_0$ |
| **Precondition** | $n > 0$ |
| **Postcondition** | $count = \sum_{i=1}^{n} 1_{\{income[i] > expenses[i]\}}$ |

[1] Visual line breaks added for readability; the JSONL record is stored as one line.

Following generation, the additional examples were manually reviewed before inclusion in the training dataset. This review aimed to ensure that the generated examples were relevant to the target programming concepts and suitable for the intended program specification and instruction-following tasks. The accepted examples were incorporated into the existing dataset in a conversational instruction-response format, forming the training corpus used for supervised fine-tuning.

Low-Rank Adaptation (LoRA) was employed as the parameter-efficient fine-tuning technique. Rather than updating all pretrained model parameters, LoRA introduces trainable low-rank matrices into selected transformer layers while keeping the pretrained weights fixed. This reduces the number of trainable parameters and the computational resources required for model adaptation (Hu et al., 2022).

Fine-tuning was conducted locally on a MacBook Pro equipped with an Apple M1 Pro processor and 16 GB of unified memory. The limited hardware resources presented a practical constraint because fine-tuning language models can require substantial memory and computational capacity. To support training on Apple silicon, the MLX framework 0.13.0 was employed. MLX is designed specifically for machine learning workloads on Apple silicon and provides optimized execution and unified-memory utilization across CPU and GPU resources (Hannun et al., 2023). Where required to complete a training run, a system-level GPU wired-memory threshold was adjusted. These measures enabled the fine-tuning experiments to be conducted entirely on consumer-grade hardware.

Rather than relying on a single training run, fine-tuning was conducted through a sequence of iterative training rounds. The initial rounds adapted 20 transformer layers using a batch size of 4 and a learning rate of $2 \times 10^{-5}$. In subsequent rounds, the number of adapted layers was increased to 26, while the batch size was reduced to 2 and the learning rate to $1 \times 10^{-5}$. A dropout rate of 0.05 and gradient checkpointing were also introduced during the later stages to support stable training under the available hardware constraints. The maximum sequence length was maintained at 2,048 tokens throughout the experiments, and no learning-rate scheduler was applied.

Each successive training round was initialized using adapter weights obtained from a preceding round or from a selected intermediate checkpoint rather than restarting from the original pretrained model. Adapter checkpoints were saved every 100 iterations, and validation was performed periodically during training. The configured validation procedure evaluated 25 validation batches at each validation step. This staged procedure enabled alternative configurations and continuation points to be examined while preserving previously learned domain-specific adaptations. Model selection was based primarily on validation performance rather than simply selecting the final checkpoint of the longest training run.

Figure 2 presents the training and validation losses associated with the candidate checkpoints examined across the seven fine-tuning rounds. Both measures decreased across successive stages. Training loss declined from 0.525 in Round 1 to 0.140 in Round 7, while validation loss decreased from 0.580 to 0.181. The validation-loss trajectory was 0.580, 0.512, 0.349, 0.309, 0.222, 0.201, and 0.181 across Rounds 1–7, respectively. Because the rounds involved staged continuation and configuration changes, the figure represents candidate-checkpoint performance across fine-tuning rounds rather than a continuous single-run learning curve.

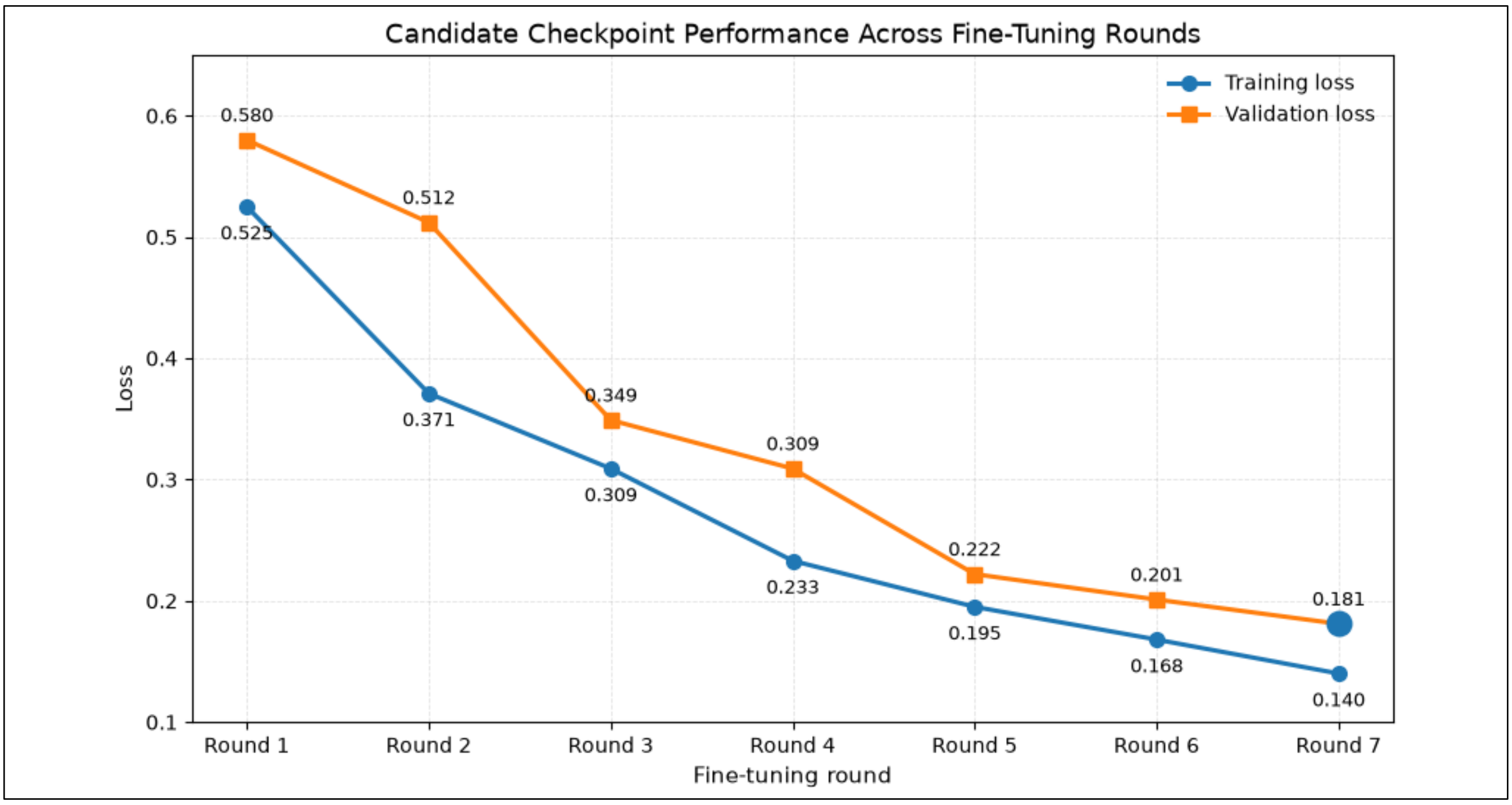

**Fig. 2** Training and validation losses of selected candidate checkpoints across seven fine-tuning rounds. The lowest validation loss (0.181) was obtained at iteration 2,800 of Round 7, with a corresponding training loss of 0.140.

Across the seven principal fine-tuning rounds, training and validation losses progressively decreased at the selected candidate checkpoints, indicating improved performance on the training and validation datasets. The lowest observed validation loss of 0.181 was obtained during Round 7 at iteration 2,800, with a corresponding training loss of 0.140. The final checkpoint of the same round did not improve upon this result. Two additional continuation rounds were subsequently conducted to determine whether further training could improve validation performance. Although training loss decreased further, the lowest observed validation losses during these continuation rounds were 0.316 and 0.317, respectively. This divergence suggests that further optimization did not improve validation performance and may indicate the onset of overfitting, although the configuration changes across rounds prevent a definitive attribution. Consequently, the checkpoint obtained at iteration 2,800 of Round 7 was selected for subsequent evaluation on the independent program-specification benchmark.

Following fine-tuning and checkpoint selection, the adapted model was prepared for local deployment. The selected model was converted to the GGUF format using the llama.cpp ecosystem. GGUF is a binary model format used by llama.cpp to store model tensors and associated metadata and is commonly used for efficient local inference, including with quantized model variants (ggml-org, n.d.).

Finally, the fine-tuned model was prepared for execution through Ollama and integrated into the Ask ME assistant. Ollama provided a convenient local inference interface through which the specialized model could be accessed by the application (Ollama, n.d.). This deployment approach enabled Ask ME to route program-specification-related queries to the locally fine-tuned model while retaining the other knowledge sources and services incorporated into the broader assistant architecture.

## 3.2 LMS Integration

The fine-tuned Program Specification Knowledge Base was integrated into the existing Ask ME system and deployed within the Canvas Learning Management System (LMS), leveraging Learning Tools Interoperability (LTI) and Canvas API technologies to enable access during students’ learning activities. LTI provides a standardized mechanism for integrating external learning tools into LMS environments (IMS Global Learning Consortium, 2019), while the Canvas API facilitates programmatic access to course-related and user-specific information (Instructure, n.d.). The integration embeds the AI assistant within students’ regular learning environment, making it accessible through the course navigation menu without requiring the use of external platforms. This approach aimed to reduce interaction friction and support continuous engagement with the tool during coursework. Within the LMS interface, students can select the Program Specification Knowledge Base and submit natural-language queries related to program specification tasks. These queries are routed to the fine-tuned model, which generates structured responses based on the input.

Upon selecting the Program Specification Knowledge Base, students are presented with a brief description of its functionality, emphasizing support for program specifications involving summation and counting patterns. Generated responses are progressively displayed within the chat interface, including structured text and formatted code blocks where applicable. Following each completed query-response interaction, students are offered an optional five-star rating mechanism through which they can evaluate their satisfaction with the generated response. The submitted feedback is associated with the selected knowledge base and user query, enabling subsequent analysis of response-level satisfaction, as described in Section 4.4.

Figure 3 illustrates the integration of the Ask ME assistant within Canvas LMS, as accessed through the platform’s Student View feature using the simulated Test Student account. The screenshot shows the course navigation menu, the selected Program Specification Knowledge Base, and the chat interface through which students can submit their queries.

A central aspect of this integration is the real-time data exchange between Canvas LMS and the Ask ME assistant, enabling access not only to course-related content but also to student-specific information relevant to the ongoing interaction. For example, when a student initiates an interaction with the assistant, the system can retrieve relevant information from Canvas, such as the student's name and other available student-related data, to contextualize and personalize its responses. As illustrated in Figure 3, the interface displays a personalized greeting to the simulated Test Student account within Canvas LMS, demonstrating how student-specific information can be incorporated into the interaction. By combining course content with information about the student initiating the interaction, the integration aims to provide more context-aware, personalized, and engaging support, reinforcing the assistant's role as an interactive and responsive educational tool.

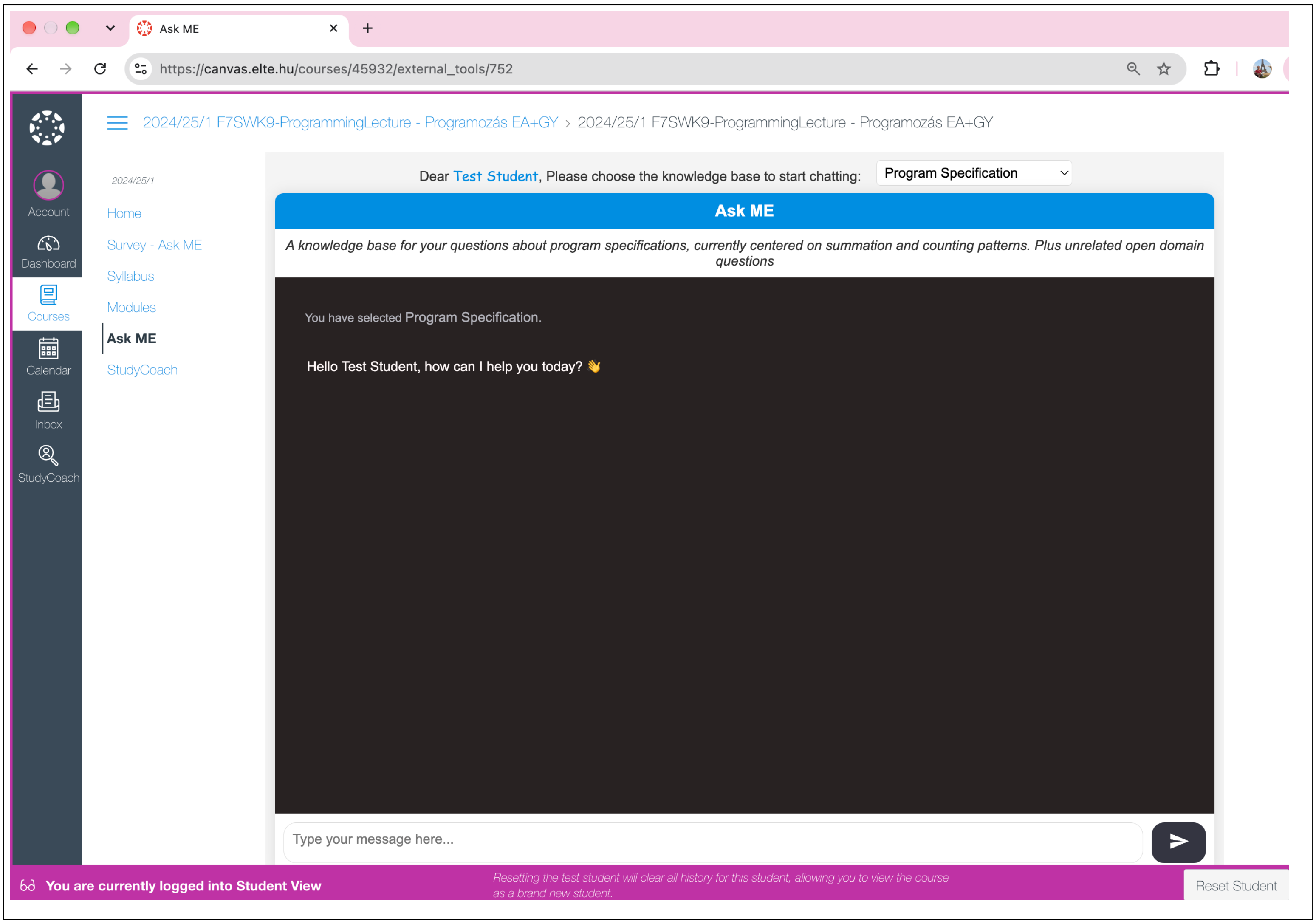

**Fig. 3** Integration of the Ask ME assistant within Canvas LMS, demonstrated through the platform’s Student View feature using the simulated Test Student account. The screenshot displays the course navigation menu, the selected Program Specification Knowledge Base, and the personalized chat interface.

# 4 Methodology

## 4.1 Research Design

This study adopts a mixed-method research design to examine the technical performance and educational use of a fine-tuned large language model (LLM) knowledge base for program specification tasks. The design combines (a) a benchmark-based evaluation of the fine-tuned model, (b) analysis of turn-level ratings submitted during authentic system use, and (c) a post-course survey focused on students' perceptions of the knowledge base. Broader survey items informed by Self-Determination Theory (SDT) and the Technology Acceptance Model (TAM) are included as contextual indicators of the Ask ME environment, rather than as knowledge-base-specific measures.

The study addresses the following research questions:

RQ1: How effectively can a fine-tuned small-scale LLM, developed using locally available computational resources, generate accurate program specifications from natural-language programming tasks compared with the base model?

RQ2: How do students perceive the effectiveness of the fine-tuned knowledge base in supporting their understanding of program specification tasks, specifically across four facets: task completion, conceptual understanding, notational conformity, and ease of access?

The three evidence sources address distinct aspects of the system. The benchmark evaluation (RQ1) measures semantic correctness and conformity with the course-defined formal representation across 200 tasks. The survey (RQ2) captures retrospective perceptions across the four specification-specific facets. The turn-level ratings capture immediate response-level satisfaction for in-scope interactions. Their combined use provides methodological triangulation across technical, behavioral, and perceptual measures.

## 4.2 Benchmark Dataset and Experimental Setup

A benchmark dataset of 200 expert-curated programming tasks with expert-developed reference specifications was constructed for this study. To guide the selection of tasks at an introductory level, the benchmark design was informed by publicly available introductory programming problem repositories, including MBPP (Austin et al., 2021) and CSEPrompts (Raihan et al., 2024). While the fundamental computational patterns and input/output structures were inspired by these external sources, the problem descriptions, terminology, and contextual scenarios were fully adapted to align with the instructional materials used in the Programming Patterns course.

The benchmark covers the two patterns included in the fine-tuning corpus: summation and counting. Tasks were selected at a level of complexity comparable to the training examples, while varying task wording, variable names, input constraints, and contextual scenarios. The benchmark tasks were held out from both the fine-tuning and validation sets; tasks known to duplicate fine-tuning instances were explicitly excluded. Each benchmark instance contains a natural-language task description and an expert-developed reference specification following the course-defined format: Input, Output, Preconditions, and Postconditions.

The base Gemma 2 2B model and the fine-tuned Gemma 2 2B model were evaluated on the same 200 tasks. Both models received an identical prompt instructing them to generate a formal program specification. Prompt wording, available decoding settings, maximum output length, and the number of generated responses were held constant across models. Each model produced one response per task, yielding 400 outputs in total. Generated outputs were retained without post-processing and stored with their task identifiers and reference specifications.

Each specification component was evaluated along two equally weighted dimensions: semantic correctness and formal representation. Semantic correctness assessed whether the model identified the required information; formal representation assessed whether that information was expressed in the course-defined notation and structural format.

For each task, the maximum score was 12 points: 3 points for each of the four specification components. Across 200 tasks, each model could therefore obtain a maximum of 2,400 points. The reported measures include total score, mean task-level score, percentage of the maximum score, component-level scores, and separate aggregate scores for semantic correctness and formal representation.

## 4.3 Annotation Rubric and Scoring

An analytic rubric was developed for the four program specification components: Input, Output, Preconditions, and Postconditions. Each component was evaluated through two equally weighted subdimensions: semantic correctness and formal representation. Each subdimension was scored on a four-level scale of 0, 0.5, 1.0, or 1.5 points. The maximum score for each component was therefore 3 points, and the maximum score for one complete specification was 12 points (Table 2).

**Table 2**. Analytic rubric for scoring semantic correctness and formal representation of program specification components.

| Dimension | 1.5 – Correct and complete | 1.0 – Mostly correct | 0.5 – Partially correct | 0 – Incorrect, absent, or not represented |
| --- | --- | --- | --- | --- |
| **Input — Semantic correctness** | All required input variables, domains or data types, and structural information are correctly identified. | The required inputs are substantially correct, but one minor variable, domain, type, or structural detail is omitted or inaccurate. | Some relevant inputs are identified, but important variables, domains, types, or structural details are missing or inaccurate. | The input is absent, unrelated, or incorrectly identified. |
| **Input — Formal representation** | The input is fully expressed using the course-defined notation, including variable domains, index ranges, and data structures. | The input mostly follows the required notation but contains a minor symbolic, structural, or formatting deviation. | Limited elements of the required notation are used, but the input is expressed mainly in natural language or substantially departs from the expected format. | The course-defined notation and format are not used. |
| **Output — Semantic correctness** | The required output variable, its domain or data type, and the result it represents are correctly identified. | The output is substantially correct, but one minor detail concerning its domain, type, or meaning is omitted or inaccurate. | The intended output is identified, but its definition is incomplete, ambiguous, or substantially inaccurate. | The output is absent, unrelated, or incorrect. |
| **Output — Formal representation** | The output variable and its domain are fully expressed using the course-defined notation. | The output mostly follows the required notation but contains a minor symbolic or formatting deviation. | Some formal elements are present, but the output is represented mainly through natural-language description. | The course-defined notation and format are not used. |
| **Precondition — Semantic correctness** | All assumptions and constraints required before execution are correct and complete. | The main constraints are correct, but one minor assumption or condition is missing or inaccurate. | At least one relevant condition is stated, but substantial constraints are omitted, overly general, or partly incorrect. | Preconditions are absent, unrelated, or logically incorrect. |
| **Precondition — Formal representation** | All constraints are expressed using the required logical and mathematical notation, including quantifiers, ranges, and relational | The precondition mostly follows the required notation but contains a minor logical, symbolic, or structural deviation. | Limited formal notation is used, but the conditions are expressed mainly in natural language or do not follow the expected structure. | The course-defined logical and mathematical representation is not used. |

| Dimension | 1.5 – Correct and complete | 1.0 – Mostly correct | 0.5 – Partially correct | 0 – Incorrect, absent, or not represented |
| --- | --- | --- | --- | --- |
| | operators where applicable. | | | |
| **Postcondition — Semantic correctness** | The relationship between input and output after execution is correct and complete, including the required programming pattern and selection condition. | The intended relationship is substantially correct, but one minor condition or detail is omitted or inaccurate. | The intended result is only partly represented, or a substantial condition, relationship, or pattern element is missing. | The postcondition is absent, describes a different computation, or is logically incorrect. |
| **Postcondition — Formal representation** | The input–output relationship is fully expressed using the course-defined mathematical notation and the correct pattern-specific formula. | The postcondition mostly follows the required notation but contains a minor symbolic, structural, or formatting deviation. | Some relevant notation is used, but the relationship is expressed mainly in natural language or lacks the expected pattern-specific formulation. | The course-defined formal representation is absent. |

The criteria were applied separately to each specification component. Table 3 summarizes the component-specific expectations used during annotation.

Semantically equivalent formulations and consistently used alternative variable names were accepted. However, a semantically correct natural-language description did not receive full formal-representation credit unless it followed the notation and organization required by the course. This approach prevents general task understanding from being treated as equivalent to mastery of formal program specification.

The score for component $c$ in task $i$ was calculated as:

$$C_{i,c} = S_{i,c} + F_{i,c}$$

where $S$ denotes semantic correctness (0-1.5) and $F$ denotes formal representation (0-1.5). The total task score was calculated as:

$$T_i = (S_{i,\text{In}} + F_{i,\text{In}}) + (S_{i,\text{Out}} + F_{i,\text{Out}}) + (S_{i,\text{Pre}} + F_{i,\text{Pre}}) + (S_{i,\text{Post}} + F_{i,\text{Post}})$$

The task-level score ranged from 0 to 12. The maximum semantic score was 6 points per task and 1,200 points across the benchmark. The maximum formal-representation score was also 6 points per task and 1,200 points across the benchmark.

**Table 3.** Component-specific expectations and maximum scores for the annotation rubric.

| Component | Semantic content evaluated | Formal representation evaluated | Maximum score |
| --- | --- | --- | --- |
| Input | Required variables, data structures, domains or types, dimensions, and index ranges. | Use of the In label and course-defined variable, domain, array, and index notation. | 3.0 |
| Output | Required result variable, its meaning, and its domain or type. | Use of the Out label and the expected formal declaration of the output variable and domain. | 3.0 |
| Precondition | All assumptions and constraints that must hold before execution. | Use of the Prec label, logical connectives, quantifiers, bounds, and mathematical constraint notation. | 3.0 |
| Postcondition | The complete relationship between inputs and output after execution, including the target programming pattern and selection condition. | Use of the Postc label and the course-defined summation or counting expression, predicates, index bounds, and mathematical notation. | 3.0 |

To establish inter-rater reliability, two annotators with knowledge of the course-defined specification framework independently scored a shared subset of 160 tasks (80% of the benchmark), selected through stratified random sampling by programming pattern. Each task was evaluated for both the base and fine-tuned models. Agreement was assessed separately for semantic correctness and formal representation using quadratically weighted Cohen’s kappa ($\kappa_{\mathrm{w}}$), based on 1,280 paired component-level ratings per dimension (160 tasks × 2 models × 4 components), with scores of 0, 0.5, 1.0, and 1.5 treated as ordered categories. Inter-rater reliability was $\kappa_{\mathrm{w}} = 0.78$ for semantic correctness and $\kappa_{\mathrm{w}} = 0.86$ for formal representation. The remaining 20% of the benchmark (40 tasks) was scored by the primary annotator, with ambiguous cases flagged and resolved through discussion with the second annotator. Disagreements within the double-scored subset were resolved through discussion and, where necessary, subject-matter expert adjudication.

## 4.4 Turn-Level User Satisfaction

Turn-level user satisfaction was collected through an optional five-star rating mechanism embedded in the Ask ME interface. Following each completed query-response interaction, students were presented with an opportunity to rate the generated response from 1 star (lowest satisfaction) to 5 stars (highest satisfaction). Only ratings associated with the Program Specification Knowledge Base were included. To isolate in-scope interactions, the analysis applied an additional task-scope filter: interactions were included only if the user prompt explicitly referenced summation or counting operations. Interactions involving other knowledge bases, out-of-scope programming patterns, or interactions without a submitted rating were excluded from rating-based calculations.

The analysis reports the frequency distribution of ratings, and the mean of those ratings. Because rating submission was optional, the reported statistics describe rated interactions only.

## 4.5 Survey Design

To address RQ2, selected items from the post-course survey administered in the previous Ask ME study were subjected to secondary analysis. The analysis includes specification-specific items designed to evaluate the fine-tuned Program Specification Knowledge Base directly across four facets: task completion, conceptual understanding, notational conformity, and ease of access (Table 4).

All items used a five-category ordered response scale (1 = strongly disagree to 5 = strongly agree). Frequencies, percentages, means, and standard deviations were calculated for each item. The four items were designed as facets of a single construct—perceived effectiveness of the knowledge base and demonstrated high internal consistency (Cronbach's $\alpha = 0.88$). A composite mean across the four items is therefore also reported.

**Table 4.** Specification-specific survey items used to evaluate the fine-tuned knowledge base.

| Dimension | Selected survey item |
| --- | --- |
| **S1. Task completion** | The Program Specification Knowledge Base helped me complete the Input, Output, Precondition, and Postcondition components of specifications for summation and counting patterns. |
| **S2. Conceptual understanding** | The Program Specification Knowledge Base helped me understand what a valid Input, Output, Precondition, and Postcondition for summation and counting patterns should contain. |
| **S3. Notational conformity** | The specifications provided by the Program Specification Knowledge Base for summation and counting patterns were expressed in the notation taught in the course. |
| **S4. Ease of access** | I could obtain the specification support I needed for summation and counting patterns without difficulty. |

## 4.6 Participants, Data Collection and Procedure

The study was conducted in a first-year introductory programming course at Eötvös Loránd University (ELTE), Hungary. The course emphasized a structured problem-solving process in which students first analyzed and understood a programming task, formulated its formal specification comprising Input, Output, Preconditions, and Postconditions, designed an appropriate algorithm using programming patterns such as summation and counting, and finally implemented the solution in C#. The study was conducted between 1 October and 1 December 2024, within the same educational setting and evaluation period as the previously published Ask ME study (Mzwri & Turcsányi-Szabo, 2026).

A total of 120 students were enrolled in the course, all of whom were over 18 years old. The cohort comprised 36 female and 84 male students. Most participants (95%) were taking the course for the first time, while most reported previous experience with general-purpose AI tools. All enrolled students had access to the Ask ME assistant through Canvas LMS.

The fine-tuned Program Specification Knowledge Base was deployed as part of the original Ask ME system and was available alongside the other knowledge bases throughout the same evaluation period. Students were introduced to accessing Ask ME and its knowledge bases through the Canvas

LMS interface and could select the Program Specification Knowledge Base when seeking support related to summation, counting, and formal specification tasks. Students could interact with the assistant during their learning activities according to their individual needs.

Interaction data were systematically stored in MongoDB collections hosted on an ELTE-provided virtual node. The recorded information included the selected knowledge base, submitted user queries, optional satisfaction ratings on a five-point scale, session identifiers, and session start and end times.

At the end of the evaluation period, students were invited to complete a post-course survey administered through a custom application integrated with Canvas LMS. The original survey comprised 28 questions covering eight thematic categories related to the Ask ME system. Of the 120 enrolled students, 101 completed the survey, corresponding to a response rate of 84.2%.

Turn-level ratings were analyzed at the interaction level, whereas survey responses were aggregated at the participant level. Open-ended responses relevant to program specification support were reviewed using a descriptive thematic approach to contextualize the quantitative findings.

The original study received ethical approval from the Ethics Committee of the ELTE Faculty of Informatics (approval code IK/164/1(2024)), and informed consent was obtained from participating students (Mzwri & Turcsányi-Szabo, 2026).

# 5 Results

## 5.1 RQ1: Performance of the Fine-Tuned and Base Models

RQ1 examined whether the fine-tuned Gemma 2 2B model generated more accurate program specifications than the base Gemma 2 2B model (checkpoint: gemma-2-2b-it). Both models were evaluated on the same 200 benchmark tasks, which were held out from both the training and the validation instances, using the analytic rubric described in Section 4.3. Each of the four specification components (Input, Output, Precondition, and Postcondition) was scored for semantic correctness and formal representation. The maximum score was 12 points per task and 2,400 points per model, comprising 1,200 points for semantic correctness and 1,200 points for formal representation. The aggregate scores reported below represent unrounded sums across all 200 tasks and could include half-point increments in the model evaluations.

### *5.1.1 Overall Benchmark Performance*

The fine-tuned model obtained 2,002.5 of 2,400 possible points (83.4%), compared with 1,051.5 points (43.8%) for the base model, a difference of 951.0 points, equivalent to 4.76 points per task. The fine-tuned model also obtained higher aggregate scores for semantic correctness (+139.5 points; 82.0% vs. 70.4%) and formal representation (+811.5 points; 84.9% vs. 17.3%). Table 5 summarizes these aggregate results by rubric dimension.

**Table 5.** Overall benchmark performance ($n = 200$ tasks).

| Measure | Base | % of max. | Fine-tuned | % of max. | Difference |
| --- | --- | --- | --- | --- | --- |
| **Semantic correctness (max. 1,200)** | 844.5 | 70.4% | 984.0 | 82.0% | +139.5 |
| **Formal representation (max. 1,200)** | 207.0 | 17.3% | 1,018.5 | 84.9% | +811.5 |
| **Combined rubric score (max. 2,400)** | **1,051.5** | **43.8%** | **2,002.5** | **83.4%** | **+951.0** |
| **Mean score per task (max. 12)** | **5.26** | **43.8%** | **10.01** | **83.4%** | **+4.76** |

### *5.1.2 Component-Level Performance*

The fine-tuned model obtained higher combined scores for all four components. The largest absolute difference was observed for Postcondition (+258.0 points), followed by Output (+238.5 points), Precondition (+229.0 points), and Input (+225.5 points). Table 6 breaks the combined rubric score down by specification component and rubric dimension.

**Table 6**. Component-level rubric performance by dimension and model ($n = 200$ tasks; maximum = 300 per dimension per component; combined maximum = 600 per component).

| Component | Semantic: Base | Semantic: FT | Formal: Base | Formal: FT | Combined: Base | Combined: FT | Difference |
| --- | --- | --- | --- | --- | --- | --- | --- |
| **Input** | 240.5 (80.2%) | 268.5 (89.5%) | 77.0 (25.7%) | 274.5 (91.5%) | 317.5 (52.9%) | 543.0 (90.5%) | +225.5 (+37.6 pp) |
| **Output** | 251.0 (83.7%) | 273.0 (91.0%) | 61.0 (20.3%) | 277.5 (92.5%) | 312.0 (52.0%) | 550.5 (91.8%) | +238.5 (+39.8 pp) |
| **Precondition** | 200.0 (66.7%) | 228.0 (76.0%) | 37.5 (12.5%) | 238.5 (79.5%) | 237.5 (39.6%) | 466.5 (77.8%) | +229.0 (+38.2 pp) |
| **Postcondition** | 153.0 (51.0%) | 214.5 (71.5%) | 31.5 (10.5%) | 228.0 (76.0%) | 184.5 (30.8%) | 442.5 (73.8%) | +258.0 (+43.0 pp) |
| **Total** | **844.5 (70.4%)** | **984.0 (82.0%)** | **207.0 (17.3%)** | **1,018.5 (84.9%)** | **1,051.5 (43.8%)** | **2,002.5 (83.4%)** | **+951.0 (+39.6 pp)** |

Semantic correctness. The base model achieved higher semantic-correctness scores for Input and Output (80.2% and 83.7%, respectively) than for Precondition and Postcondition (66.7% and 51.0%, respectively). For the fine-tuned model, semantic correctness ranged from 71.5% for Postcondition to 91.0% for Output. The largest semantic gain was observed for Postcondition (+61.5 points), followed by equal gains for Input and Precondition (+28.0 points each); the smallest gain was observed for Output (+22.0 points).

Formal representation. The base model achieved partial formal-representation credit for all components (ranging from 10.5% for Postcondition to 25.7% for Input). These low formal-representation scores, relative to the corresponding semantic scores, indicate that identifying relevant task elements did not consistently translate into the course-defined notation. The fine-tuned model achieved formal-representation scores ranging from 76.0% for Postcondition to 92.5% for Output. The largest formal gain occurred for Output (+216.5 points), followed by Precondition (+201.0 points), Input (+197.5 points), and Postcondition (+196.5 points).

### ***5.1.3 Representative Task Analysis***

To illustrate the practical implications of the quantitative findings, Table 7 presents a rubric-based comparison of the two models' outputs for a representative task: *"Write a program specification that counts the number of positive integers in an array of n.".* Figure 4 presents the corresponding Ask ME responses for this task. As illustrated in Figure 4(a), the fine-tuned model generates a structured specification using the course-defined Input, Output, Precondition, and Postcondition notation, whereas the base model's response in Figure 4(b) relies predominantly on natural-language explanations and does not provide a formally expressed postcondition.

**Table 7.** Rubric scores for the representative task comparison (maximum = 1.5 per dimension; 12 per task).

| Rubric dimension | Base model | Fine-tuned model |
| --- | --- | --- |
| Input - Semantic correctness | 1.5 | 1.5 |
| Input - Formal representation | 0.5 | 1.5 |
| Output - Semantic correctness | 1.5 | 1.5 |
| Output - Formal representation | 0.5 | 1.5 |
| Precondition - Semantic correctness | 1.0 | 1.0 |
| Precondition - Formal representation | 0.0 | 1.5 |
| Postcondition - Semantic correctness | 0.0 | 1.5 |
| Postcondition - Formal representation | 0.0 | 1.5 |
| Semantic subtotal (max. 6) | 4.0 | 5.5 |
| Formal-representation subtotal (max. 6) | 1.0 | 6.0 |
| **Combined score (max. 12)** | 5.0 | 11.5 |

**a) Fine-tuned Gemma 2 2B model**

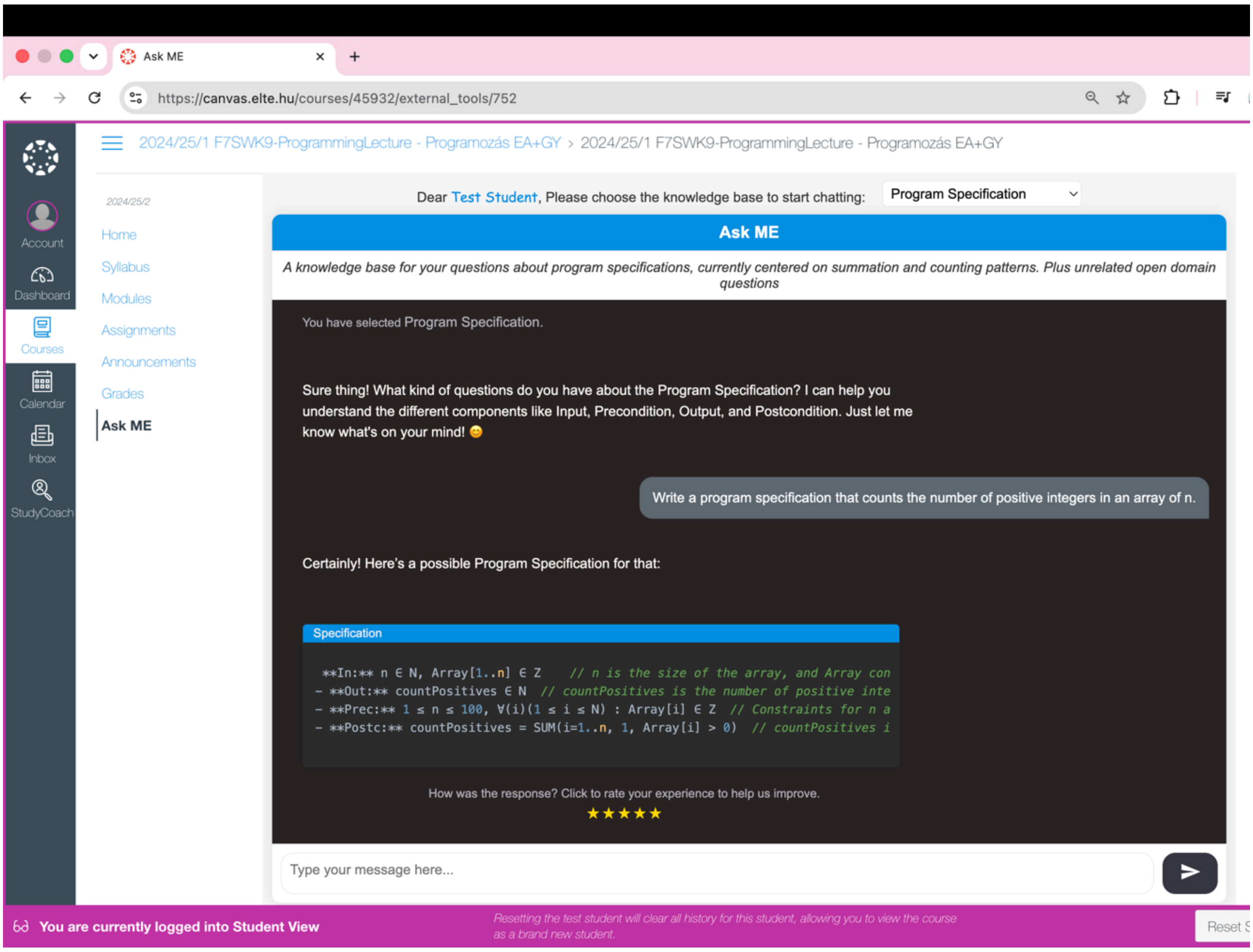

b) **Base Gemma 2 2B model**

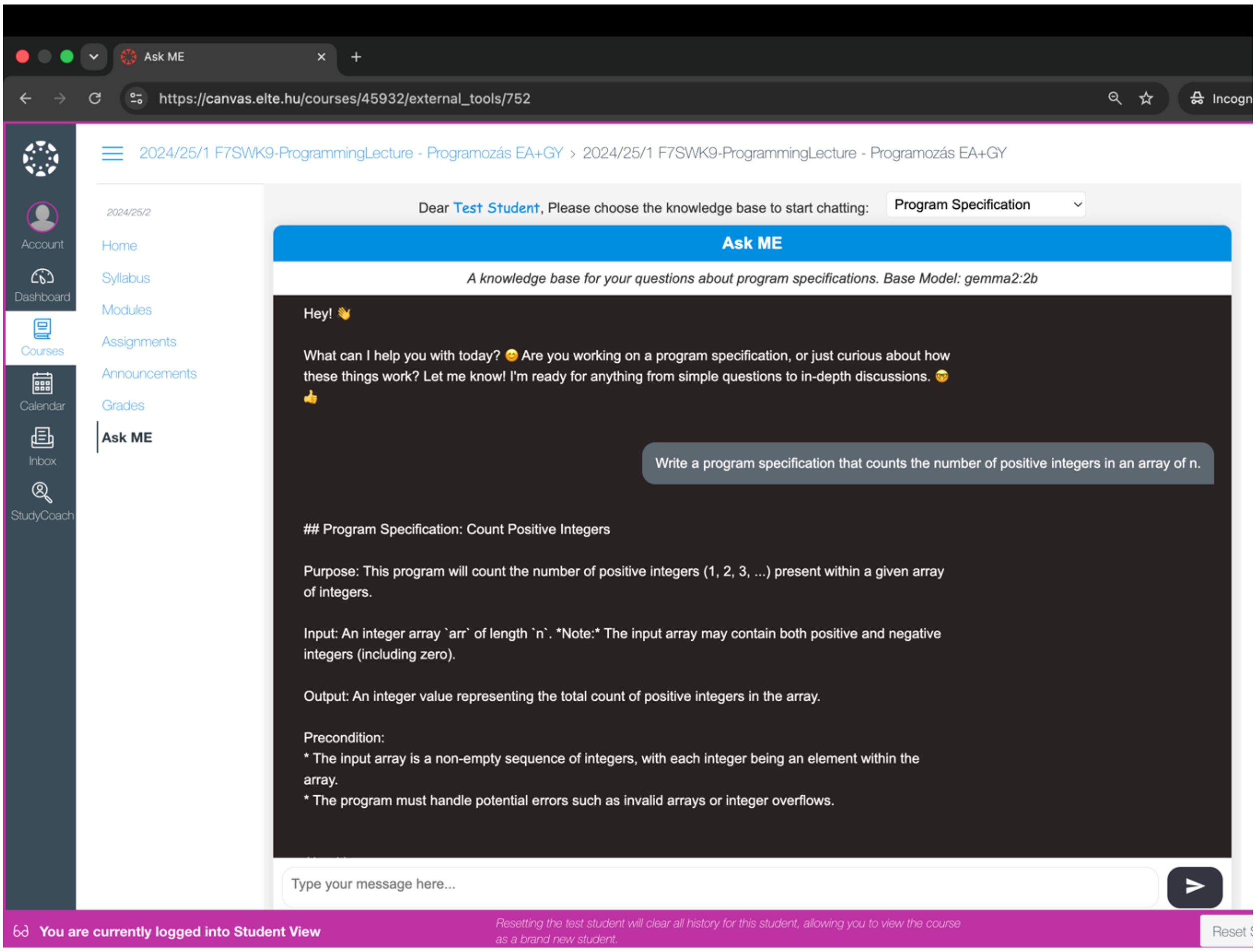

**Fig. 4** Representative Ask ME responses for the positive-integer counting task: (a) fine-tuned model and (b) base model. The screenshots illustrate their output formats; Table 7 reports expert-assigned scores**.**

The expert reference specified all four required fields using the course-defined mathematical notation. The fine-tuned model reproduced all four fields in the required notation and achieved a combined score of 11.5/12 (5.5/6 semantic correctness; 6.0/6 formal representation). The base model, by contrast, identified the general task entities but produced predominantly natural-language explanation, did not provide a valid Postcondition in either semantic or formal terms, and included algorithmic and implementation-oriented content outside the specification task. This example illustrates the distinction between semantic and formal scoring seen in the aggregate results (Table 5), although a single example is not representative of the full benchmark distribution: the representative base-model output's partial semantic correctness (4.0/6 semantic points; Table 7) did not translate into the formal representation the course requires (1.0/6 formal points).

## 5.2 RQ2: Student Perceptions of the Fine-Tuned Knowledge Base

RQ2 examined students' perceptions of the Program Specification Knowledge Base in supporting program specification tasks. Three sources of evidence are analysed: four specification-specific post-course survey items on perceived effectiveness, optional turn-level satisfaction ratings attached to summation and counting interactions, and a descriptive review of system logs used to contextualise neutral and negative responses.

The survey facets also provide a conceptual link to the study's technical and pedagogical objectives: perceived task completion relates to the combined rubric score in RQ1, notational conformity to its formal-representation dimension, and conceptual understanding to the knowledge base's intended learning support.

### *5.2.1 Perceived Effectiveness of the Knowledge Base*

Table 8 reports the distribution of responses to the four specification-specific items ($n = 101$). Responses were strongly positive across all four facets. Ease of access (S4) received the highest agreement (92.1%; mean 4.46, SD 0.79), followed by notational conformity (S3, 88.1%; mean 4.39, SD 0.86), task completion (S1, 82.2%; mean 4.23, SD 0.97), and conceptual understanding (S2, 81.2%; mean 4.21, SD 1.04). The composite mean across the four items was 4.32 (SD = 0.79; $\alpha = 0.88$), indicating that the four items formed a measure with high internal consistency.

**Table 8.** Student perceptions of the Program Specification Knowledge Base across four facets ($n = 101$).

| Facet | SA n (%) | A n (%) | N n (%) | D n (%) | SD n (%) | Agree+ n (%) | Mean (SD) |
| --- | --- | --- | --- | --- | --- | --- | --- |
| **S1. Task completion** | 50 (49.5) | 33 (32.7) | 11 (10.9) | 5 (5.0) | 2 (2.0) | 83 (82.2) | 4.23 (0.97) |
| **S2. Conceptual understanding** | 52 (51.5) | 30 (29.7) | 10 (9.9) | 6 (5.9) | 3 (3.0) | 82 (81.2) | 4.21 (1.04) |
| **S3. Notational conformity** | 57 (56.4) | 32 (31.7) | 7 (6.9) | 4 (4.0) | 1 (1.0) | 89 (88.1) | 4.39 (0.86) |
| **S4. Ease of access** | 59 (58.4) | 34 (33.7) | 4 (4.0) | 3 (3.0) | 1 (1.0) | 93 (92.1) | 4.46 (0.79) |
| **Composite** | — | — | — | — | — | — | **4.32 (0.79);** $\boldsymbol{\alpha = 0.88}$ |

*Note. n = 101. SD = sample standard deviation (÷ n−1). 5-point Likert scale (1 = strongly disagree, 5 = strongly agree). Items were designed as facets of perceived knowledge-base effectiveness. Percentages may not sum to exactly 100.0 because of rounding.*

Crucially, the data show that between 7.9% and 18.8% of students were neutral or disagreed with the positive statements. This variance indicates that the perceived effectiveness of the knowledge base was not universal, which raises the question of what drove the negative evaluations. Section 5.2.3 explores this through a descriptive log review.

### *5.2.2 Turn-Level Satisfaction for Rated In-Scope Interactions*

Figure 5 reports the optional satisfaction ratings submitted by students for summation and counting interactions, the two patterns represented in the fine-tuning corpus. These ratings provide interaction-level corroboration of the survey findings, but they measure satisfaction with individual responses rather than perceived learning support.

The mean rating was 4.75 out of 5, and 93.4% of submitted ratings were 4 or 5 stars, including 87.0% at 5 stars. These optional ratings reflect satisfaction with rated summation and counting interactions and should not be interpreted as evidence of the technical correctness of the generated specifications.

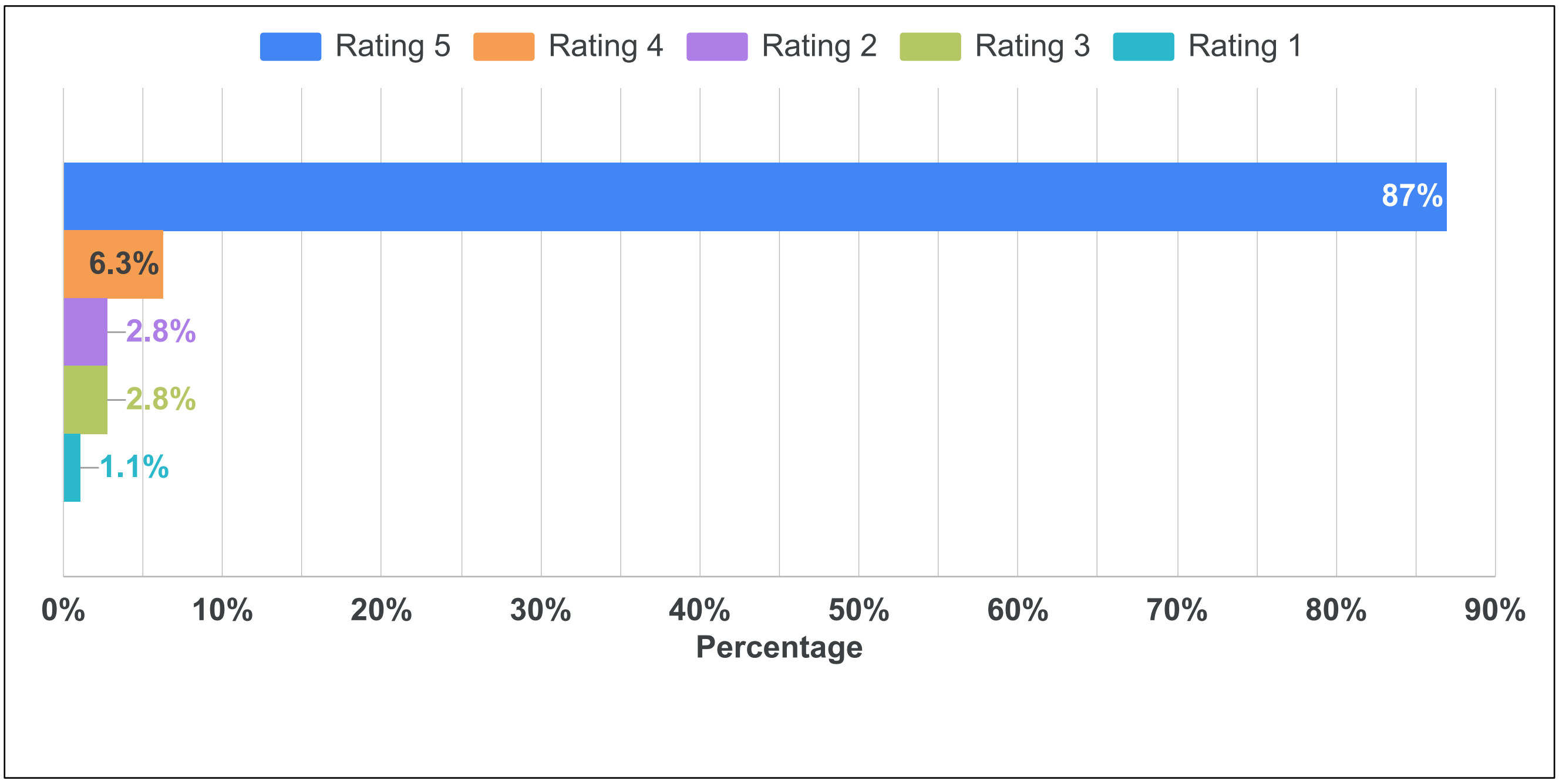

**Fig. 5** Turn-level satisfaction ratings for rated summation and counting interactions

### *5.2.3 Contextualisation of Neutral and Negative Task-Specific Responses*

A striking divergence emerges between the survey results and the turn-level ratings. The survey indicated that between 7.9% and 18.8% of students were neutral or disagreed that the knowledge base was effective. Yet, when students explicitly opted to rate an in-scope interaction (summation or counting), 93.4% gave it 4 or 5 stars.

A descriptive review of system logs and open-ended responses suggests that this divergence may be attributable, in part, to scope contamination. Because the fine-tuned model was trained exclusively on summation and counting patterns, its outputs for out-of-scope tasks may not have conformed to the course's formal specification notation. Students may have evaluated the knowledge base based on their broader experiences with the tool, rather than considering only their in-scope interactions. Consequently, difficulties encountered with out-of-scope programming patterns may have negatively influenced their overall perceptions of the knowledge base. The review is descriptive and does not establish a definitive causal relationship.

# 6 Discussion, Limitations, and Future Work

## 6.1 Discussion

The benchmark results demonstrate a substantial descriptive advantage for the fine-tuned model over the base model on the 200 course-aligned tasks. The fine-tuned model obtained 2,002.5 of 2,400 possible points (83.4%), whereas the base model obtained 1,051.5 points (43.8%). This advantage was most pronounced for formal representation: the fine-tuned model scored 84.9%, compared with 17.3% for the base model. Crucially, the base model's performance dropped sharply on Preconditions (66.7% semantic vs. 12.5% formal) and Postconditions (51.0% semantic vs. 10.5% formal), where outputs must express constraints and input–output relations with precision. This divergence suggests that identifying task-relevant information does not necessarily ensure conformity with the course-defined formal notation. The finding extends previous demonstrations of LLM capabilities in introductory programming (Finnie-Ansley et al., 2022) and is conceptually consistent with challenges reported in automated formal specification generation (Ma et al., 2025), although those studies address different tasks and evaluation criteria.

From an educational perspective, a model that responds with prose, an algorithm, or source code instead of the required formal specification may bypass the problem-formulation activity that students are expected to undertake. This concern aligns with research emphasizing the importance of preserving problem-solving and algorithmic-thinking skills as generative AI becomes increasingly integrated into programming education (Denny et al., 2024; Prather et al., 2023). The base model in particular exhibits a gradual performance decline moving from inputs/outputs to preconditions and postconditions, a trend that remains visible in the fine-tuned model, despite substantial gains across all four components. This aligns with the observation that postconditions require multi-variable relational constraints and state-change assertions that are inherently more challenging to formulate than simple input-output typing. The improvement in formal representation (from 17.3% to 84.9%) is consistent with the training procedure promoting the course-defined output convention alongside semantic task content; however, the lower postcondition score indicates that this alignment remains incomplete.

This technical alignment was achieved through parameter-efficient adaptation. LoRA freezes the pre-trained model weights and injects trainable low-rank matrices into selected layers, reducing the number of trainable parameters compared with full-parameter fine-tuning (Hu et al., 2022). Despite updating only a subset of the model's parameters, the adapted model achieved 84.9% formal-representation performance, compared with 17.3% for the base model. This aligns with evidence that pre-trained language models exhibit a low intrinsic dimensionality during downstream adaptation (Aghajanyan et al., 2021), consistent with the possibility that LoRA can reinforce course-specific representational conventions without full-parameter retraining. Furthermore, the adaptation was conducted locally using MLX on an Apple M1 Pro system with 16 GB of unified memory. Recent work on memory-efficient fine-tuning has demonstrated that such techniques substantially lower the hardware barrier to domain adaptation (Dettmers et al., 2023). The present study adds a complementary data point: the Gemma 2 2B model, which comprises approximately 2.6 billion parameters and was adapted using LoRA on consumer-grade hardware, can generate course-conformant specifications within the evaluated task space. This demonstrates feasibility in this setting rather than establishing a general resource-efficiency benchmark, but it is directly relevant to educational institutions requiring local data governance and privacy-preserving control over proprietary course materials for inference by the specialized program-specification model without relying on an external model API (Suvernev et al., 2026).

Student-perception results (RQ2) were generally positive, but 7.9% to 18.8% of students were neutral or disagreed across survey items, whereas 93.4% of optional in-scope interaction ratings were 4 or 5 stars. One possible explanation for this contrast is "scope contamination." The descriptive review suggests that some students may have used the knowledge base for programming patterns outside the fine-tuning scope (e.g., search, copy, multi-item selection), for which the model’s correctness was not assessed by the present benchmark. Difficulties with such out-of-scope tasks may have conflicted with students' expectations of a general-purpose AI assistant and negatively influenced their overall survey responses despite high satisfaction on rated in-scope interactions. This phenomenon resonates with the concept of the "jagged technological frontier" (Dell’Acqua, et al., 2026), where AI systems excel at some tasks within a domain while failing unexpectedly at adjacent ones. Furthermore, experimental work on forecasting algorithms found that users lost confidence more quickly in algorithms than in human forecasters after observing errors (Dietvorst et al., 2015), while an experiment in a chatbot service-failure setting found that communication style influenced satisfaction and trust through perceived warmth (Cai et al., 2024). Practically, these findings underscore established human–AI interaction guidelines emphasizing that specialized systems must explicitly communicate what they can and cannot do upfront to prevent users from applying a general-purpose mental model to a task-scoped model (Amershi et al., 2019).

An important point of convergence in the study lies between the technical and perceptual evidence. In RQ1, the fine-tuned model achieved 84.9% on formal representation. In RQ2, 88.1% of students independently agreed that the specifications were expressed in the notation taught in the course (S3). While the exact percentages differ (as expected, given that one is expert rubric scoring and the other is student self-report), the direction is identical. Technical benchmark scoring and student perceptions offer complementary, but not directly comparable, evidence consistent with course-specific representational alignment.

These findings have two major implications for educational practice. First, they demonstrate that course-aligned, domain-specific AI tools can be developed on consumer-grade hardware, potentially widening access to AI for institutions with limited cloud resources. Furthermore, locally hosted inference can reduce the need to transmit student queries and course materials to external model providers, offering institutions greater control over data processing and addressing privacy concerns associated with educational AI (Kasneci et al., 2023). This approach may also support data-protection objectives under the General Data Protection Regulation (GDPR), provided that appropriate technical and organizational safeguards are implemented (European Parliament & Council of the European Union, 2016). Local inference can additionally reduce dependence on proprietary cloud-based services and avoid recurring API fees for the specialized model, although its long-term cost-effectiveness depends on operational and maintenance requirements. Second, they highlight the necessity of expectation management and routing in specialized AI deployment. Institutions should clearly communicate the capabilities and limitations of specialized models or implement routing mechanisms for out-of-scope queries, consistent with established human–AI interaction guidelines (Amershi et al., 2019). Without such measures, the “jagged frontier” of the specialized model may frustrate students, and negative experiences with out-of-scope tasks may affect their perceptions of its value for the intended learning activities.

## 6.2 Limitations

The study has several limitations that bound the scope of its claims. First, the technical evaluation was restricted to the two program patterns represented in the fine-tuning corpus—summation and counting—and the 200-task benchmark, although held out from training and validation, is an in-distribution evaluation. Research on shortcut learning and syntactic heuristics shows that strong performance on a standard test set need not transfer to more challenging evaluation conditions (Geirhos et al., 2020; McCoy et al., 2019). The present results demonstrate higher rubric performance on this course-defined task space, but remaining weaknesses in Precondition and Postcondition scores and the in-distribution benchmark do not establish that the model generalises to unseen patterns such as search, decision, or recursive specifications. Whether the learned notational convention transfers beyond the two trained patterns is an empirical question the current design does not answer. Although 80% of the benchmark tasks were independently double-scored with strong inter-rater agreement, the remaining 20% were evaluated by a single annotator, potentially introducing some rater-dependent variability into the benchmark scores.

Second, the student-perception analysis relied on specification-specific items selected from the original Ask ME survey rather than on a separately validated psychometric instrument. Although the items were designed to map onto the study's technical and pedagogical framework, and although the composite showed acceptable internal consistency, bespoke items carry known validity risks: respondents may interpret item wording differently from the researchers' intent, and self-report measures are susceptible to social desirability bias and acquiescence (Krosnick, 1999; Podsakoff et al., 2003). The four-item design therefore supports descriptive characterisation of perceived effectiveness but does not support strong claims about the underlying structure of student perceptions.

Third, the turn-level satisfaction ratings were optional and therefore subject to voluntary response bias: students who chose to rate an interaction may differ systematically from those who did not, and the resulting distribution may therefore be unrepresentative of all users (Bethlehem, 2010; Groves, et al., 2009). The descriptive log review used to contextualise neutral and negative survey responses shares a related constraint: behavioural trace logs require interpretation in relation to learning theory and instructional context and do not, by themselves, establish why students responded as they did (Gašević et al., 2015). The "scope contamination" interpretation is therefore offered as a plausible mechanism consistent with the data, not as a demonstrated causal effect.

Fourth, the study was conducted in a single course at a single institution, with 101 respondents to the post-course survey. The importance of institutional and pedagogical context in educational technology (Castañeda & Selwyn, 2018) provides a reason for caution when generalising from a single institution. The findings should therefore be read as evidence that the approach is technically feasible and aligned with course-specific outputs in this setting, rather than as a claim that the same magnitudes would replicate across courses, disciplines, or institutions with different specification conventions and different levels of prior programming experience.

## 6.3 Future Work

The limitations of the present study suggest several clear directions for future research. First, regarding technical generalisation, future work should expand the fine-tuning corpus to include a wider array of programming patterns, such as search, decision-making, and recursive specifications. This would allow researchers to evaluate whether the model learns a transferable representational convention or merely memorises pattern-specific templates (Geirhos et al., 2020). Furthermore, to address the hypothesized "scope contamination" in student perceptions, future iterations of the tool should implement a multi-agent routing architecture. Such a system would use a classifier to detect whether a student's query falls within the fine-tuned domain; if it does, the query is routed to the specialized model, and if it falls outside that scope, it is routed to a general-purpose LLM. This would manage student expectations and preserve the tool's perceived utility across a broader range of tasks.

An additional direction is to systematically compare parameter-efficient fine-tuning with prompt engineering techniques, including zero-shot, structured instruction, few-shot, and reasoning-oriented prompting. Although the present study demonstrated substantial improvements over the base model through LoRA fine-tuning, it did not establish whether comparable improvements in course-defined formal representation could be achieved through carefully designed prompts without modifying model parameters. Related educational research has demonstrated the relevance of prompt engineering for generative AI-supported learning. Mzwri and Turcsányi-Szabo (2025) reported positive student perceptions of prompt engineering in a self-regulated learning environment, while identifying differences in the perceived accessibility and difficulty of individual prompt patterns. Prior research has also demonstrated the importance of demonstration selection and format in in-context learning (Min, et al., 2022), while comparisons of fine-tuning and few-shot prompting in educational assessment contexts have reported task- and model-dependent outcomes (Walsh et al., 2025). Future experiments should therefore evaluate these approaches using the same model architecture, held-out benchmark tasks, and analytic rubric, comparing semantic correctness, formal representation, computational requirements, and inference efficiency. Combining few-shot prompting with fine-tuning could also be examined to determine whether the approaches provide complementary benefits.

Second, future research must move beyond self-reported perceptions to measure actual learning outcomes. Future studies should use controlled designs with direct assessments of learning and retention, as illustrated by the experimental approach of Kazemitabaar et al. (2023). Alongside this, there is a need to develop and validate a dedicated psychometric instrument for evaluating program specification knowledge bases. The four bespoke items used here provided a useful descriptive measure, but a validated multi-item scale would enable more robust structural equation modelling and subgroup comparisons across different student demographics and prior programming experience.

Third, the context of the study should be broadened. Replicating this fine-tuning approach across multiple institutions, diverse educational cultures, different programming languages, and different academic disciplines would test the generalizability of the learned representational conventions and the external validity of the findings. Finally, future work should investigate the long-term sustainability of local deployment. While this study demonstrated the feasibility of fine-tuning on consumer-grade hardware, longitudinal studies are needed to assess the maintenance costs, energy consumption, and scalability of running such models for entire cohorts of students over multiple academic years.

# 7 Conclusion

This study investigated whether a locally fine-tuned small language model could bridge the gap between generic AI assistance and the specific formal notation required in an introductory programming course. By employing Low-Rank Adaptation (LoRA) on a Gemma 2 2B model, the study addressed a persistent challenge in educational technology: general-purpose LLMs can generate executable code, but they often fail to produce the structured, course-defined Input–Output–Precondition–Postcondition specifications that students are expected to learn. The findings demonstrate that targeted, parameter-efficient fine-tuning using 2,700 training instances from a 3,000-instance course-specific dataset (with 300 held out for validation) substantially reduced this representational mismatch within the evaluated task space.

The empirical evidence from the 200-task benchmark and the student survey converges on a clear conclusion. Technically, the fine-tuned model achieved strong performance (83.4% combined rubric score), substantially outperforming the base model (43.8%), with formal-representation performance increasing from 17.3% to 84.9%; however, combined performance remained lower for Preconditions (77.8%) and Postconditions (73.8%) than for Input and Output. In the survey, students reported perceptions consistent with this alignment; a clear majority (81.2% to 92.1%) agreed that the knowledge base was effective, with the highest agreement observed for ease of access (92.1%) and notational conformity (88.1%). The comparison between expert rubric scoring and student self-report offers complementary evidence of perceived and observed alignment with course notation, but it does not directly establish improvements in students' independent learning outcomes. Furthermore, the proposal of 'scope contamination' as a possible explanation for why out-of-scope queries may have negatively coloured overall student perceptions offers a hypothesis for future investigation of how students evaluate specialized educational AI tools.

Ultimately, this study makes a dual contribution to the field. Technically, it demonstrates that a course-specific language model can be adapted using consumer-grade hardware (an Apple M1 Pro with 16 GB of memory), potentially lowering barriers to localized educational AI development and democratizing AI access for institutions with limited resources or stricter data-governance needs. Pedagogically, it shows that AI should not merely be a generic coding assistant, but an instructional tool aligned with the representational conventions of the curriculum. As generative AI becomes increasingly embedded in higher education, the findings suggest that the future of educational AI lies not only in scaling up general models, but in thoughtfully adapting smaller, locally hosted models to meet specific, localized pedagogical objectives.